# An Autonomous Power-of-Two-Choices Layer-4 Load Balancer for Programmable Switching ASICs

**Ting-Ching Hung, Chien Chen, and Jyh-Cheng Chen**
Department of Computer Science, National Yang Ming Chiao Tung University, Hsinchu 300093, Taiwan
Corresponding author: Ting-Ching Hung (e-mail: andyhone.cs08@nycu.edu.tw), Chien Chen (chienchen@nycu.edu.tw), Jyh-Cheng Chen (jcc@nycu.edu.tw)

---

## Abstract

Switch-based Layer-4 load balancers achieve line rate by hashing the five-tuple to a backend, but a hash cannot observe how long a flow lives or how many sessions a server already carries. Under the heavy-tailed flow sizes measured in datacenters this produces persistent imbalance. Least-connection-first selection removes it in principle, but a fixed-function match-action pipeline cannot scan $n$ counters in one pass, so published designs implemented in P4 switches—such as LCF and DPPLCF—delegate the choice to a controller and inherit its throughput ceiling. This paper presents **Po2C**, a family of power-of-two-choices Layer-4 load balancers performing least-connection-style selection inside an Intel Tofino-1 pipeline: hardware random number generators draw backend indices, the pipeline reads their live session counters from parallel register arrays, and commits the connection to the lighter one in constant time; no packet on the forwarding path reaches the control plane. Po2C applies the textbook two-choice rule; two variants are measured against it. Across a prolonged hardware stress test driving web-search traffic from 100 to 10,000 connections per second, all three hold handshake success above 99.98 percent and per-connection consistency at 100.000 percent, and reach a peak-to-mean server load ratio of 1.010 against 1.145 for stateful hashing on the same switch. Relative to Po2C, the two variants move in opposite directions: **Po2C-H** (adding a memoized best to two samples) gains 0.0276 in Jain’s Fairness Index (JFI) at 5.7 standard deviations above Po2C, whereas **H-Best** (replacing the second sample with the memoized best) loses 0.0301 in JFI at 6.2 standard deviations below Po2C. Sampling breadth, not retained state, does most of the fairness work; H-Best trades part of that margin for twice the connection-table depth, a choice worth making when capacity rather than fairness is the binding constraint.

---

## I. Introduction

Modern hyperscale datacenters, driven by the exponential growth of microservices, cloud applications, and AI workloads, rely heavily on Layer-4 Load Balancers (L4LBs) to distribute incoming client traffic across large pools of backend servers. L4LBs map public Virtual IP addresses (VIPs) to private Destination IP addresses (DIPs) via Network Address Translation (NAT). A non-negotiable correctness requirement for any L4LB is strict Per-Connection Consistency (PCC): all packets belonging to the same TCP five-tuple must be deterministically directed to the exact same backend server throughout the entire connection lifetime. Any violation of PCC disrupts the end-host TCP state machine, triggering connection resets and application-level errors.

Production hardware load balancers commonly rely on static hashing (e.g., ECMP) or consistent hashing (e.g., SilkRoad [1]). While hashing achieves multi-terabit line-rate throughput and low memory overhead, it is fundamentally load-blind. Hashing distributes connections based on mathematical uniform share rather than actual server occupancy. However, extensive measurements of datacenter traffic reveal that flow sizes follow heavy-tailed distributions [2], where a small fraction of “elephant” flows carry the vast majority of bytes and persist for extended durations, alongside a high-volume arrival of short-lived “mice” flows. When multiple elephant flows hash to the same backend server, that server suffers severe CPU and bandwidth exhaustion, while neighboring servers remain underutilized.

Least-Connection-First selection inherently eliminates load imbalance by dynamically dispatching incoming connections to the backend server with the fewest active sessions. Programmable switching ASICs using P4 [32] enable fine-grained packet inspection at line rate. Previous research has demonstrated that a P4 switch can inspect TCP control flags (SYN, FIN, RST) directly in the data plane, maintaining real-time active session counts without host-side agents or periodic network telemetry queries [3].

However, translating real-time session tracking into line-rate least-connection selection has remained an unresolved challenge. A reconfigurable match-action pipeline executes a strictly feed-forward, loop-free sequence of stages. Computing an exact minimum (argmin) across $n$ server counters cannot be expressed in hardware for realistic server pools. Consequently, earlier switch-based least-connection mechanisms remain tethered to an external software controller:

- **In LCF [3]**, the data plane mirrors each incoming SYN packet to the controller via Packet-In. The controller queries its internal min-heap, selects the optimal DIP, installs a match-action rule in the switch, and reinjects the SYN. While optimal in distribution fairness, this synchronous interaction introduces prohibitive connection setup latency and creates an insurmountable flow-setup bottleneck that collapses under modest connection churn.
- **In DPPLCF [4]**, the decision is decoupled from the forwarding path by proactively writing the least-loaded candidate into switch registers. The switch forwards the SYN at line rate using this pre-assigned candidate and notifies the controller via an asynchronous digest. However, the controller must still install connection table entries for subsequent packets. In high-churn environments, the digest and entry-installation pipelines saturate, causing uninstalled flows to miss the connection table and funnel onto a single default candidate, creating severe herd effect micro-bursts and TCP resets.

Both architectures reveal an inescapable conclusion: any per-flow control-plane interaction—whether synchronous or asynchronous—bounds system throughput by the controller’s software service rate, rendering it incapable of sustaining high-churn datacenter traffic.

To eliminate this bottleneck, this paper presents **Po2C**, a fully autonomous, data-plane Layer-4 load balancer implemented on an Intel Tofino-1 switching ASIC. Rather than computing an intractable global minimum, Po2C leverages the Power-of-Two-Choices principle [5], [6]: sampling two random backend servers and selecting the lighter one exponentially reduces maximum server load from $\Theta(\log n/\log\log n)$ to $\Theta(\log\log n)$ above the average, including the asymmetric refinement of Vöcking [25]. Crucially, drawing two samples and reading two register arrays in parallel stages can be executed natively within restricted match-action hardware in constant pipeline time.

The principal contributions of this work are as follows:

1. **Fully Autonomous Line-Rate Architecture**: We design an entirely data-plane L4LB where candidate sampling, least-loaded selection, two-pass atomic connection tracking, and NAT forwarding execute in the P4 ingress pipeline at line rate, completely removing the control plane from the packet forwarding path.
2. **In-Pipeline Collision Resolution and State Management**: We implement a hardware-native collision-tag verification and secondary hashing scheme in data-plane registers, guaranteeing 100.000% PCC and autonomous idle session reclamation without controller intervention.
3. **Exploration and Trade-Off Analysis of Po2C Variants**: We implement and evaluate three distinct P4 pipeline configurations:
   - **Po2C**: The canonical baseline sampling two random backends ($i^* = \min(\text{Rnd}_0, \text{Rnd}_1)$).
   - **Po2C-H**: Augmenting the two random samples with a memoized historical best candidate ($i^* = \min(\text{Best}, \text{Rnd}_0, \text{Rnd}_1)$).
   - **H-Best**: Pairing a single random whole-pool sample with the memoized best ($i^* = \min(\text{Best}, \text{Rnd})$), which eliminates inter-array read dependencies, collapses pipeline depth from 12 to 10 stages, and doubles concurrent connection capacity to 524,288 mappings.
4. **Comprehensive Hardware Evaluation**: We conduct an extensive testbed campaign using an Intel Tofino-1 switch, 100G interfaces, TRex stateful traffic generator, and 20–40 containerized backend servers. We demonstrate sustained >99.98% handshake completion and 1.010 peak-to-mean server load ratio up to 10,000 CPS, scale-out adaptation within 2.5 seconds, and quantify the exact architectural trade-offs among the variants.

The remainder of this paper is organized as follows: Section II reviews the evolution of Layer-4 load balancing and details the control-plane bottlenecks of prior designs. Section III presents the system design, P4 pipeline implementation, and physical resource consumption of the Po2C family. Section IV reports comprehensive hardware experimental results. Section V discusses operating trade-offs and practical deployment considerations. Section VI concludes the paper.

---

# II. Background and Motivation

This section provides background on Layer-4 load balancing, explains how active TCP session counts serve as an in-network load signal, and analyzes the architectural bottlenecks that limit existing controller-dependent stateful load balancers.

## A. Evolution of Layer-4 Load Balancing and Per-Connection Consistency

In cloud datacenters, Layer-4 load balancers serve as the front door for all user-facing services. Incoming packets addressed to a VIP are translated to a selected DIP. Maintaining Per-Connection Consistency (PCC) is essential: once a connection is mapped to a backend server, every subsequent packet belonging to that five-tuple must reach the identical server. Violating PCC disrupts TCP sequence numbers, triggers resets, and breaks application transactions.

Surveys of software-defined load balancing catalogue this space in more detail than is possible here [9]. Load balancers have evolved across three primary paradigms:

1. **Software-Based Load Balancers**: Systems like Ananta [10] and Maglev [11] manage connection state in server memory and execute hashing or weighted distribution on commodity x86 CPUs. Kernel-bypass architectures like Katran [12] improve forwarding efficiency. However, software load balancers remain constrained by CPU core limits, memory bus contention, and high per-packet latency during traffic spikes.
2. **Hardware-Accelerated and Hybrid Balancers**: Hybrid approaches like Duet [13] offload steady-state forwarding to switch hardware while retaining connection state management in software. Hardware-centric designs like SilkRoad [1] embed consistent hashing into programmable switching ASICs, storing connection tables in switch memory to maintain PCC during backend pool updates. While these systems achieve multi-terabit line-rate throughput, their selection logic remains load-blind: connections are assigned based on mathematical hash partitions, incapable of sensing backend server utilization. WCMP [14] improves fairness within the hashing paradigm by weighting group members rather than by observing load, Beamer [15] reaches similar consistency statelessly by carrying a backend hint in the packet, and Barbette et al. [16] and Kogias et al. [17] preserve per-connection consistency without a shared connection table. None of these observes backend load; they solve the consistency problem, not the balance problem.
3. **In-Network Load-Aware Balancers**: Recent architectures endeavor to incorporate load signals into forwarding decisions. Approaches like HULA [18] and DRILL [19] route around network-fabric congestion, while Charon [20] and Maat [21] estimate server load or embed state in packet headers. However, embedding state into TCP headers requires non-standard end-host modifications that risk middlebox interference. Spotlight [22] and the design of Zhang et al. [23] additionally factor in application server state, and machine-learning approaches to the same goal have also been proposed [24], at the cost of a training pipeline in the control plane.

## B. TCP Session Count as an In-Network Load Signal

An effective load-aware balancer requires an accurate, low-overhead metric reflecting backend server workload. Server-side metrics like CPU utilization or queue occupancy require telemetry agents and control-channel bandwidth, yielding feedback that is inherently delayed.

In contrast, active TCP connection count serves as an efficient proxy for server load that can be gathered entirely within the network fabric [3]. Because TCP explicitly signals connection setup (SYN) and teardown (FIN, RST) in its header, a P4 programmable switch can passively inspect these control flags at line rate. By maintaining a stateful counter array $\hat{L}_i(t)$ corresponding to each backend $D_i$, the switch increments the counter upon a completed handshake and decrements it upon observing teardown flags. Because over 99.9% of datacenter traffic is TCP [30], this provides real-time load visibility without generating additional measurement traffic or requiring host-side modifications.

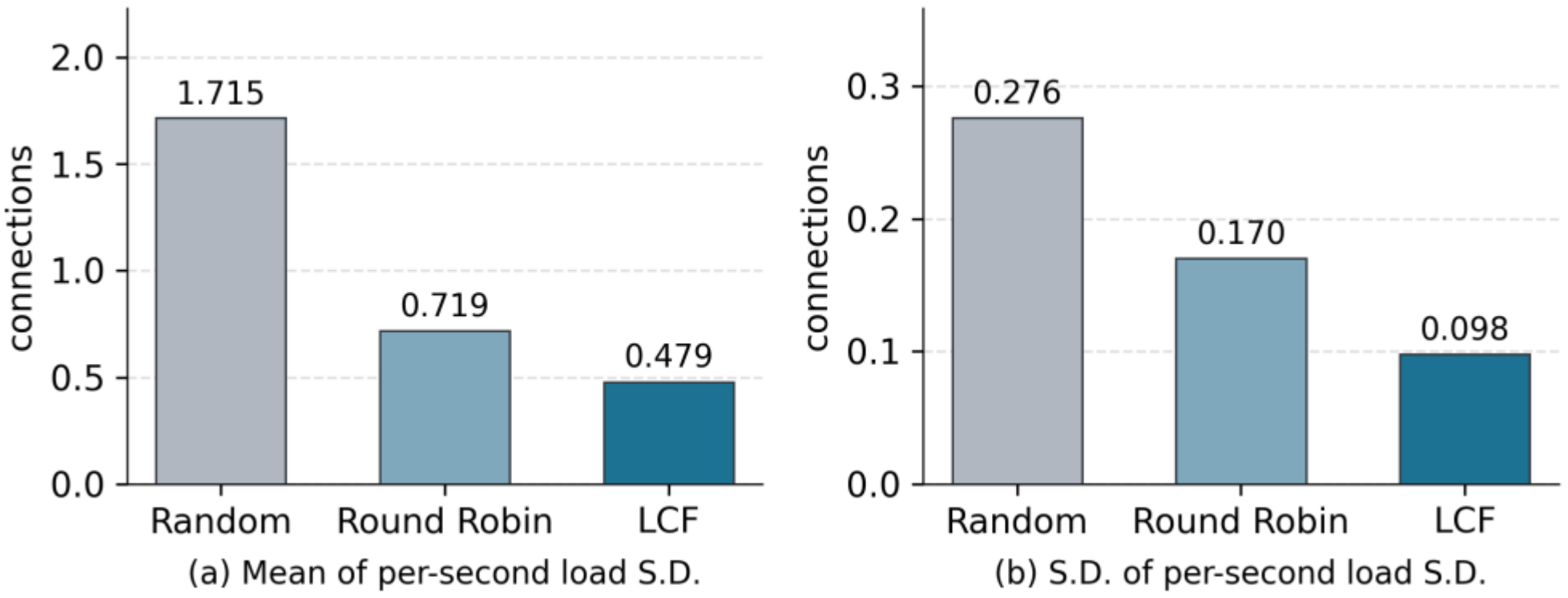

**Fig. 1.** *Load-balance stability of random, round-robin, and least-connection selection under a real-world datacenter traffic model, reproduced from data reported in [3]. (a) Mean of per-second load standard deviation (lower is better): Random = 1.715, Round Robin = 0.719, LCF = 0.479 connections. (b) Standard deviation of per-second load standard deviation (lower is better): Random = 0.276, Round Robin = 0.170, LCF = 0.098 connections.*

The necessity of load-aware selection is illustrated in Fig. 1. Under identical heavy-tailed traffic, Round Robin yields a mean per-second standard deviation of 0.719 connections, and Random selection yields 1.715 connections, compared to 0.479 for least-connection selection. Round Robin distributes arrival counts evenly, yet suffers a 50% higher imbalance because equal arrivals do not result in equal server occupancy when flow durations vary widely. When elephant flows persist on specific servers, load-oblivious hashing fails to restore balance. This dependence on holding time rather than arrival count is long established in the web-server scheduling literature [7], and is sharpened in datacenters, where traffic classes with very different duration profiles share one backend pool [8].

## C. The Control-Plane Bottleneck in Flow Establishment

While programmable data planes excel at line-rate forwarding for established flows, prior switch-based least-connection architectures encounter severe bottlenecks during new connection establishment due to control-plane coupling:

1. **Synchronous Bottleneck in LCF**: In LCF [3], an incoming SYN packet that misses the connection table triggers a Packet-In event to the local switch CPU. The controller queries its internal min-heap, selects the least-loaded server, executes a synchronous WriteTableEntry RPC to program the switch connection table, and reinjects the packet via Packet-Out. Detailed profiling reveals that the synchronous gRPC table installation requires 1–2 ms per flow. This serial dependency caps controller service capacity at approximately 150–200 CPS. When connection arrival exceeds this rate, the Packet-In software queue overflows, median setup latency escalates past 400 ms, and connection establishment drops catastrophically.
2. **Asynchronous and Staleness Bottleneck in DPPLCF**: DPPLCF [4] eliminates synchronous Packet-In latency by having the controller proactively write the optimal DIP into data-plane registers (CandidateDIP_*), allowing the switch to forward SYNs immediately and notify the controller via asynchronous packet digests. However, subsequent packets still require the controller to install connection table entries. Under connection churn exceeding 500 CPS, two compounding failure modes emerge:
   - **Table Installation Saturation**: The controller’s digest processing and table-writing rate (~61 writes/s under thrashing) cannot match arrival rates. As a result, subsequent ACK packets arrive before the table entry is installed.
   - **Herd Effect and RST Storms**: When uninstalled ACK packets miss the connection table, the data plane falls back to the static candidate register. In high-churn bursts, thousands of uninstalled flows funnel onto the single top-1 backend server. This herd effect overwhelms the backend’s TCP listen backlog, provoking TCP RST storms that cut 3-way handshake completion to 95–97% at 750 CPS and about 80% at 10,000 CPS.

These empirical realities demonstrate that offloading parts of the selection logic or relying on asynchronous control loops does not eliminate the fundamental scalability bottleneck. Achieving multi-terabit load balancing requires relocating both load tracking and candidate selection entirely into the data plane.

---

# III. System Design and Implementation

This section details the architecture of Po2C, explaining the data-plane selection engine, stateful memory organization, two-pass commit mechanism, hardware-native collision resolution, and the physical pipeline resource footprint.

## A. Architectural Overview and Selection Engine

The Po2C architecture enforces a strict separation of concerns: the P4 data plane autonomously handles all packet forwarding, random index generation, server load comparisons, connection table management, hash collision resolution, and address translation. The control plane is restricted to off-path telemetry collection and coarse-grained server health management (e.g., setting dead server registers to maximal load to exclude them from selection). No data packet ever triggers a control-plane interrupt or remote procedure call. Efficient runtime control interfaces for this ASIC exist [29] and would lower the cost of the monitoring path, but no forwarding decision depends on it.

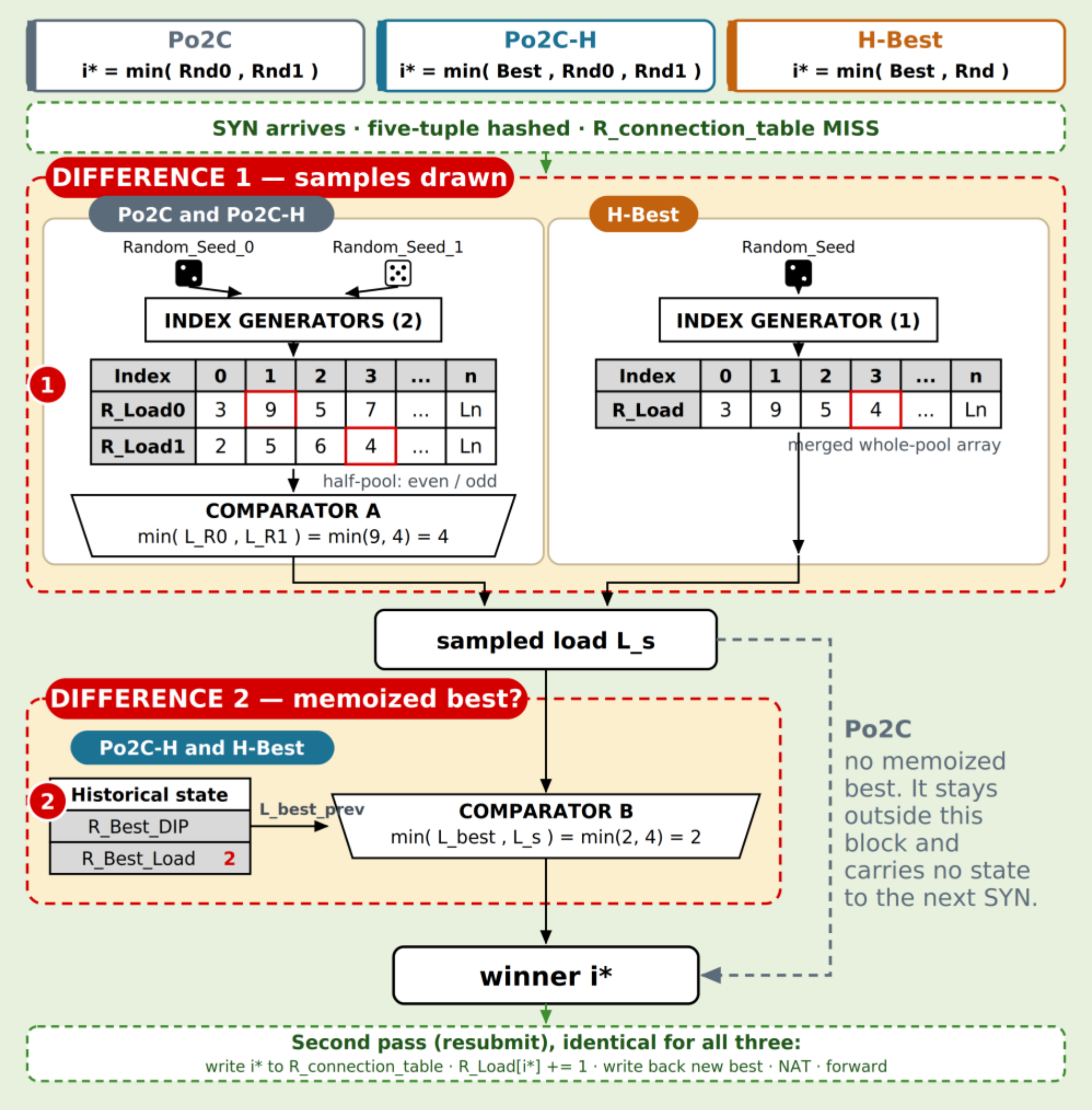

**Fig. 2.** *The selection engine shared by the Po2C family variants, highlighting the two structural points of divergence: the number of samples drawn on a connection table miss, and whether a memoized historical best candidate participates in the comparison.*

To realize line-rate least-connection load balancing within a feed-forward RMT pipeline, Po2C adapts the Power-of-Two-Choices paradigm. As illustrated in Fig. 2, the selection engine operates across three variant configurations:

1. **Po2C (Canonical Baseline)**:
   When an incoming SYN packet misses the connection table, the data plane generates two independent random backend indices $(\text{idx}_0, \text{idx}_1)$ using two dedicated hardware random number generators driven by distinct CRC-16 polynomials and nanosecond ingress timestamps. To avoid hardware read contention across pipeline stages, the backend server pool is split into two disjoint register arrays: R_Load0 storing session counts for even-indexed servers, and R_Load1 for odd-indexed servers. The pipeline reads both counters in parallel stages and selects the lighter backend:

$$i^* = \text{argmin}\left(\hat{L}(\text{idx}_0), \hat{L}(\text{idx}_1)\right) \qquad (1)$$

2. This decision is purely stateless across connections; no state is retained for subsequent arrivals.

3. **Po2C-H (Historical Memory Extension)**:
   Po2C-H maintains the two half-pool random samples $(\text{idx}_0, \text{idx}_1)$ and introduces a pair of 256-entry register arrays, R_Best_DIP and R_Best_Load, which record the least-loaded DIP and its session count discovered by recent connections for each VIP. The selection rule executes a three-way comparison:

$$i^* = \text{argmin}\left(\hat{L}_{\text{best}}, \hat{L}(\text{idx}_0), \hat{L}(\text{idx}_1)\right) \qquad (2)$$

4. This historical memoization allows a lightly loaded server, once identified, to attract incoming flows until subsequent samples discover an even lighter candidate, accelerating load convergence during bursty arrivals.

5. **H-Best (Capacity-Optimized Single-Group)**:
   H-Best evaluates whether the memoized best candidate can replace the second random sample. It draws a single index idx uniformly across the entire server pool and performs a two-way comparison:

$$i^* = \text{argmin}\left(\hat{L}_{\text{best}}, \hat{L}(\text{idx})\right) \qquad (3)$$

6. Because only one counter is read from the server pool, the two half-pool register arrays are merged into a single R_Load array of $2^{16}$ slots. Crucially, this eliminates the inter-array read dependency, freeing one random number generator, one CRC-16 hash unit, and recovering two full match-action pipeline stages.

## B. Stateful Memory Management and Two-Pass Commit

Coordinating state creation across connection tracking and backend counter updating presents a classic race condition in programmable switches. A single packet cannot atomically insert a connection table entry, update the load counter, and rewrite packet headers in one pipeline pass due to stage dependency boundaries.

Po2C resolves this through the hardware **Resubmit** primitive:

- **Pass 1 (Selection and Packaging)**: An incoming SYN packet queries the connection table (R_connection_table) using a 5-tuple hash. On a miss, the packet enters the selection engine. The hardware samples the load registers, performs the comparator logic, packages the selected backend index $i^*$ and operation type into a resubmit header, and recirculates the packet to the ingress parser.
- **Pass 2 (State Commit and Forwarding)**: The presence of the resubmit header instructs the pipeline to bypass selection. In this pass, the switch atomically writes $i^*$ into R_connection_table, increments the corresponding backend’s counter in R_Load, initializes the idle timestamp in R_LastSeen, performs NAT destination address rewrite, and emits the packet toward the selected backend.

For established connections, subsequent data packets hit R_connection_table on Pass 1, execute NAT translation, and forward directly in a single pass. Connection termination follows a symmetric two-pass teardown: when a FIN or RST packet is identified, the entry is cleared from R_connection_table, the server’s load register is atomically decremented, and the packet is forwarded to ensure proper end-to-end teardown.

## C. Hardware Autonomous Collision Resolution and Idle Eviction

Because full exact-match flow tables exceeding millions of entries require prohibitive SRAM and control-plane rule programming, Po2C stores connection states in register arrays indexed by a truncated 18-bit hash of the five-tuple (262,144 slots). Hash collisions must therefore be handled entirely within the data plane to prevent connection state corruption:

1. **Tag-Based Secondary Collision Resolution**: Alongside the assigned backend index, each slot in R_connection_table stores an 8-bit verification tag generated from an independent secondary hash polynomial. Upon a table hit, the incoming packet’s calculated tag is compared against the stored tag. If the tags match, the packet belongs to the established flow. If the tags mismatch, a collision is detected: the packet is tagged with a collision flag, recirculated via resubmit, and re-indexed using a secondary hash polynomial into a dedicated collision table R_collision. This completely preserves PCC without dropping packets or involving the control plane.
2. **Lazy Eviction for Silent Terminations**: Connections that terminate abnormally without FIN or RST packets (e.g., client crashes or half-open timeouts) risk leaking active session counts. To prevent state pollution, Po2C implements lazy eviction: each slot records an aging timestamp in R_LastSeen. When a new SYN hashes to an occupied slot whose recorded timestamp exceeds a 60-second idle threshold, the switch reclaims the slot, decrements the previous backend’s counter to remove the phantom session, and assigns the slot to the new connection.

## D. Switch Pipeline Resource Footprint and Feasibility

To provide network architects with a rigorous understanding of hardware feasibility, we profile the implementation on an Intel Tofino-1 switching ASIC compiled with Intel Barefoot SDE 9.13.3 (bf-p4c). In high-speed programmable switching ASICs, hardware resources are governed by the Reconfigurable Match-Action Table (RMT) architecture [26]. Unlike general-purpose CPUs or software packet forwarders, programmable ASICs operate under strict physical layout boundaries where every operation must complete in deterministic clock cycles without pipeline stalls. Each functional hardware resource plays a specific role in line-rate packet forwarding and is consumed by our algorithms as follows:

1. **Match-Action Pipeline Stages (Pipeline Depth)**: In an RMT switching ASIC, physical stages form a strictly feed-forward, loop-free execution pipeline where sequential data dependencies cannot execute concurrently within a single clock cycle. Each physical stage provides an isolated set of match crossbars, SRAM/TCAM tables, and ALUs. Sequential dependencies—such as calculating a hash, performing a table lookup, comparing counter values, and rewriting packet headers—require traversing successive physical stages. In the Po2C architecture, the canonical baseline Po2C and the memoized Po2C-H allocate **12 of 12 available physical stages (100.0%)** due to the dependency chain of reading two disjoint half-pool load arrays, executing comparator logic, and performing connection table operations. In contrast, H-Best occupies only **10 of 12 stages (83.3%)**. By pairing a single random whole-pool sample with the historical best, H-Best unifies the server load registers into a single array, eliminating the second array-read dependency. This reclaims **2 full physical stages (16.7% of total pipeline stages)**, providing valuable headroom for co-locating standard routing, access control lists, or in-band network telemetry (INT) on the same switch silicon.

2. **Static RAM (SRAM) Blocks (On-Chip Memory Units)**: High-speed switching ASICs operate at terabit line rates where packet processing decisions must complete within single-digit nanoseconds, precluding the use of off-chip DRAM due to its 50–100 ns access latency. On-chip SRAM blocks, distributed uniformly across pipeline stages, store exact-match tables, action parameters, packet counters, and stateful register arrays. Across the 960 physical SRAM blocks provided by the Tofino-1 ASIC, Po2C consumes **132 of 960 SRAM blocks (13.8%)**, and Po2C-H consumes **136 of 960 SRAM blocks (14.2%)**. These blocks house the 262,144-slot connection tracking table (R_connection_table), the secondary collision table, aging timestamps, and backend session counters. H-Best consumes **149 of 960 SRAM blocks (15.5%)**—an increase of only 17 blocks (1.7% of total switch SRAM). Crucially, this modest allocation directly finances a **doubling of concurrent connection table capacity from $2^{18}$ to $2^{19}$ slots (524,288 active sessions)**. Holding substantial per-flow state in data-plane registers this way is established practice, heavy-hitter detection being one example [27]; what remains awkward is that resizing such state normally requires a full pipeline recompile, and runtime-programmable extensions to the RMT model remain an open research direction [28]. By comparison, data-plane stateful hashing (Hash) uses **68 of 960 SRAM blocks (7.1%)**.
3. **Map RAM Units (Cross-Stage State Sharing Memory)**: In the RMT architecture, register memory located in one stage cannot be directly accessed by ALUs in subsequent stages without specialized interconnect memory. Map RAM units serve as the hardware addressing and crossbar routing bridge that allows multiple physical SRAM blocks to be aggregated across adjacent stages into logically deep, continuous register arrays. Across 576 total Map RAM blocks in the Tofino-1 ASIC, Po2C allocates **110 of 576 blocks (19.1%)**, Po2C-H allocates **114 of 576 blocks (19.8%)**, and H-Best allocates **135 of 576 blocks** to support its deeper connection table indexer, well within physical routability limits.
4. **Stateful ALUs (Atomic Read-Modify-Write at Line Rate)**: Stateful Arithmetic Logic Units are the most computationally intensive and strictly rationed functional units on the ASIC, with each physical stage containing only 4 Stateful ALUs. Paired directly with register blocks, Stateful ALUs execute atomic read-modify-write operations on packet headers and persistent switch state in a single clock cycle at line rate, handling atomic increments/decrements (e.g., active session tracking), min/max comparisons, and conditional state updates without risking packet-level race conditions. Across 48 total Stateful ALUs across the ingress pipeline (4 ALUs $\times$ 12 stages), Po2C employs **9 of 48 ALUs (18.8%)**, Po2C-H employs **11 of 48 ALUs (22.9%)** to accommodate the historical best update logic, and H-Best employs **9 of 48 ALUs (18.8%)**. Peak per-stage utilization is strictly **2 of 4 ALUs (50.0%)**, leaving 50% stateful compute capacity available in every stage for telemetry, congestion notification, or metering.
5. **Random Number Generators and Hash Distribution Units**: Programmable ASICs rely on dedicated hardware hash generators and pseudo-random seed units to compute multi-polynomial CRC16, CRC32, or identity hashes over packet headers and pipeline metadata, transforming hash outputs into table or register selection indices. Po2C and Po2C-H employ two hardware random number generators driven by independent CRC polynomials to draw candidate indices $\text{idx}_0$ and $\text{idx}_1$ concurrently. In contrast, H-Best requires only one random number generator, halving RNG hardware consumption and eliminating cross-stage generation contention.

---

# IV. Experiment Result

This section evaluates the empirical performance of the Po2C family on an Intel Tofino-1 hardware testbed. We analyze transient handshake overhead and in-flight stability, load distribution fairness and peak load suppression, dynamic scale-out responsiveness, sensitivity across heavy-tailed flow-size distributions, and backend pool scaling.

## A. Experimental Testbed and Methodology

The experimental evaluation was conducted on an enterprise-grade hardware testbed comprising:

- **Switch Hardware**: An Edgecore Wedge 100BF-32X switch equipped with an Intel Tofino-1 switching ASIC running Barefoot SDE 9.13.3.
- **Traffic Generation**: A dedicated traffic generator host running TRex v3.08 connected to the switch via 100 GbE interfaces. TRex was configured in Advanced Stateful (ASTF) mode, executing full TCP client and server protocol stacks with dynamic window sizing, socket buffers, and retransmission mechanisms.
- **Backend Server Cluster**: A cluster of 20 to 40 containerized Nginx HTTP application instances deployed across backend servers connected via 100 GbE links.
- **Workload Profile**: Traffic was driven by an empirical DCTCP web-search flow-size distribution [30] discretized into 64 logarithmically spaced buckets ranging from 10 KB to 30 MB. Target connection arrival rates were swept from 100 to 10,000 CPS.

To ensure statistical rigor, each data point represents the mean across five completely independent experimental runs (N1 through N5), with error bars depicting sample standard deviations ($\pm 1\sigma$). Each run consists of a 60-second test window preceded by a 20-second warmup on freshly re-initialized switch and controller instances, measuring steady-state performance across a 30-second measurement window ($t = 15$s to $t = 45$s).

The evaluated load balancing schemes are:

- **Po2C**: The canonical data-plane two-choice load balancer in (1).
- **Po2C-H**: The two-choice load balancer with historical best memoization in (2).
- **H-Best**: The single-sample plus historical best load balancer with doubled table capacity in (3).
- **Hash**: Stateful 5-tuple hashing maintaining connection state in data-plane registers (SilkRoad-style data plane without cuckoo relocation).
- **DPPLCF**: Proactive pre-assigned least connection load balancer (evaluated with Top-1 and Top-K candidates) [4].
- **LCF**: Traditional reactive controller-in-the-loop least connection load balancer [3].

## B. Transient Handshake Overhead and In-Flight Stability

Connection establishment latency and handshake completion success represent the primary operational gating metrics for any Layer-4 load balancer. Under high connection churn, control-plane bottlenecks manifest immediately during the TCP three-way handshake.

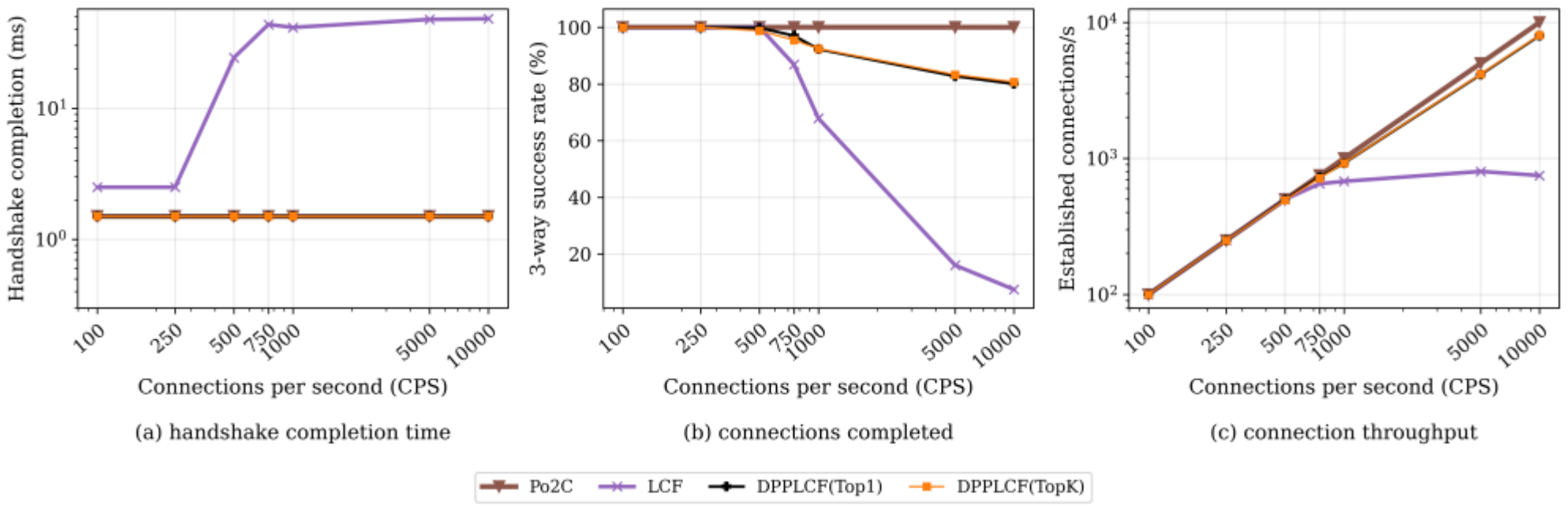

**Fig. 3.** *The control-loop argument in one figure, mean over five slots. (a) Handshake completion time, the interval from the client’s own SYN — read back from the TCP timestamp option in a server-side capture — to the server’s receipt of the first ACK. (b) Three-way handshake success against offered load. (c) Established connections per second against offered load, log-log. Po2C stands for the whole data-plane family: Po2C, Po2C-H, H-Best and Hash measure identically on all three panels, confirmed down to 0.50 ms over 60,000 flows on a dedicated spot check for panel (a). LCF and both DPPLCF candidate forms are shown individually.*

Fig. 3 presents the 3-pane control-loop evaluation across offered loads from 100 to 10,000 CPS. Across the entire sweep, Po2C, Po2C-H, H-Best, and Hash maintain **100.000% Per-Connection Consistency (PCC)** with zero session resets. In contrast, LCF suffers consistency degradation (falling to 98.306% at high loads).

1. **Handshake Completion Time (Fig. 3a)**:
   We evaluate handshake completion time, defined as the full round-trip duration from the client’s initial SYN transmission (extracted via the TCP timestamp option) through server SYN-ACK and client ACK, until the server receives the final ACK. For the autonomous data-plane family (Po2C, Po2C-H, H-Best) and Hash, handshake completion delay remains pinned at the physical round-trip hardware floor of **1.5 ms** across the entire arrival rate spectrum from 100 to 10,000 CPS. The two-pass resubmit mechanism executes within 400 nanoseconds inside the switch pipeline, imposing zero measurable delay on end-to-end handshake completion.
   In sharp contrast, LCF exhibits severe latency inflation: setup delay escalates from 2.5 ms at 100 CPS to 24.3 ms at 500 CPS. Beyond 500 CPS, as the synchronous gRPC control-plane queue saturates, setup delay surges exponentially, reaching a median of **43.5 ms** and a 99th percentile of **417.1 ms** at 750 CPS, causing widespread client-side SYN retransmissions.

2. **Three-Way Handshake Success Rate (Fig. 3b)**:
   Handshake completion rate reflects the percentage of initiated TCP handshakes that successfully establish. Po2C, Po2C-H, and H-Best sustain **>99.980%** handshake completion up to 10,000 CPS, matching the stateless Hash baseline. H-Best achieves an unbroken **100.000%** completion rate across all five runs at every tested rate. Conversely, controller-coupled designs collapse under moderate load:

   - **LCF** maintains 99.996% success up to 500 CPS, but plummets to 86.842% at 750 CPS, drops to 67.866% at 1,000 CPS, and suffers complete collapse to **7.488%** at 10,000 CPS. The synchronous Packet-In queue overflows, causing the switch CPU to drop new SYN packets.
   - **DPPLCF** in its top-K form holds to 98.798% at 500 CPS and falls to 92.426% at 1,000 CPS and 80.688% at 10,000 CPS; its top-1 form tracks it closely at 99.796% at 500 CPS, 92.266% at 1,000 CPS,

and 80.030% at 10,000 CPS. While staging candidate decisions asynchronously buys DPPLCF substantial throughput headroom compared to LCF’s synchronous round trip, controller processing still degrades under heavy churn.

3. **Sustained Connection Throughput (Fig. 3c)**:
   Fig. 3c confirms that Po2C, Po2C-H, and H-Best scale connection setup throughput linearly with offered load, achieving an un-degraded **10,000 completed connections per second**. DPPLCF tracks the offered-load line up to 750 CPS and then falls slightly below it in step with its success-rate drop (completing 8,069 of 10,000 offered CPS at the top of the sweep). In contrast, LCF caps out abruptly: its established rate plateaus between **650 and 800 connections per second** across the entire range above 500 CPS, demonstrating an absolute admission-limited ceiling imposed by the software controller.

## C. Load Distribution and Fairness Under Stress

Having established that the Po2C family provides stable, line-rate connection setup without control-plane drops, we evaluate load-distribution fairness across the 20 backend servers using Jain’s Fairness Index (JFI):

$$J(x_1, x_2, \ldots, x_n) = \frac{(\sum_{i=1}^{n} x_i)^2}{n \cdot \sum_{i=1}^{n} x_i^2} \qquad (4)$$

where $x_i$ is the active session count on backend server $i$.

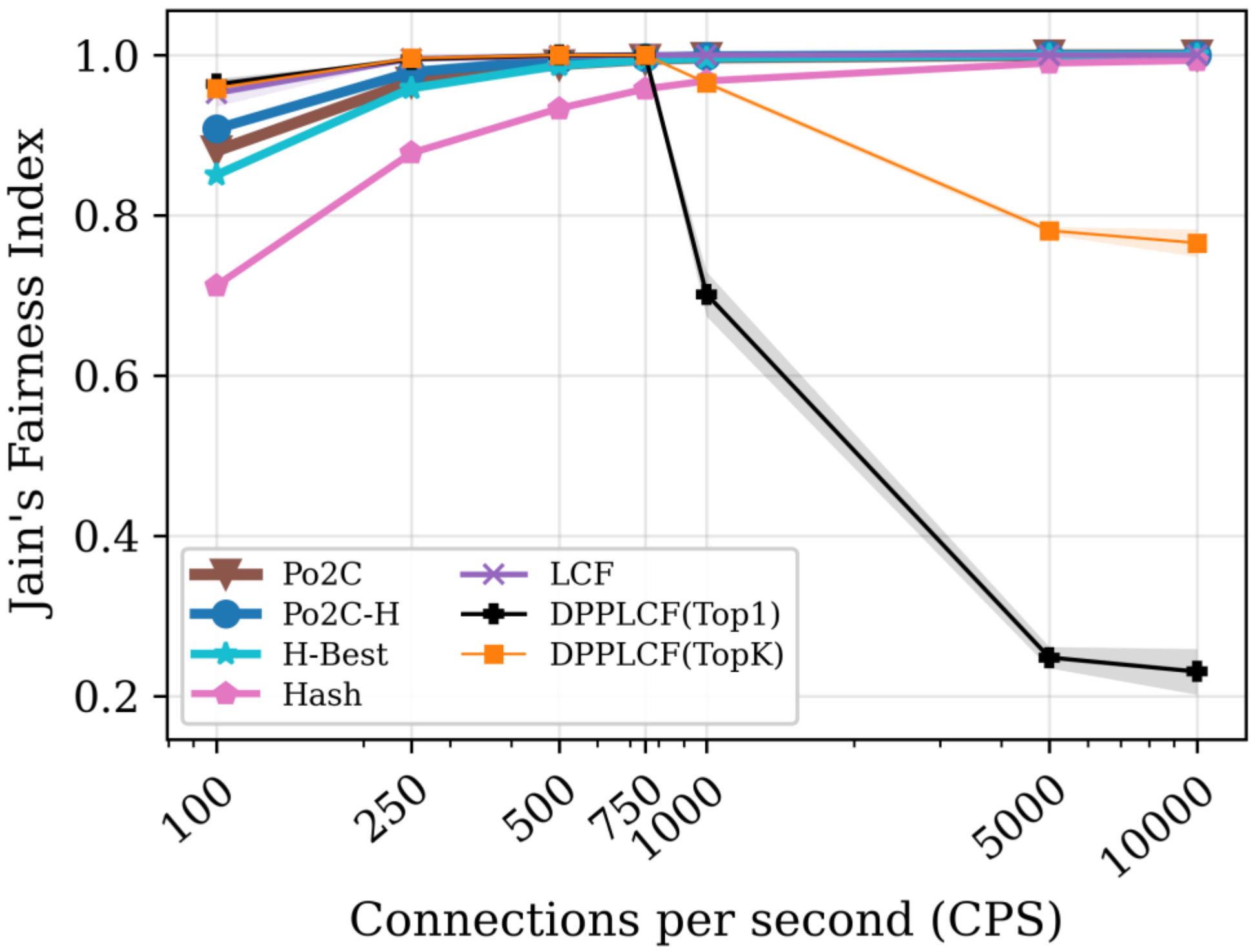

**Fig. 4.** *Jain’s Fairness Index (JFI) across offered loads from 100 to 10,000 connections per second; DPPLCF crosses below between 750 and 1,000 connections per second; LCF’s own fairness, the best of any approach measured, is quoted in the text for the rates at which it remains deployable.*

Fig. 4 plots JFI across all seven approaches:

- **Po2C Family vs. Hash**: The Po2C family consistently occupies the upper band of fairness across all rates. At 1,000 CPS, Po2C reaches **0.9967** compared to **0.9677** for Hash—a substantial difference of 0.0290 that exceeds inter-slot standard deviation by two orders of magnitude. At 100 CPS, the gap widens to 0.168.
- **DPPLCF Dynamic Crossover**: Below 750 CPS, DPPLCF achieves near-perfect fairness (0.9999 at 500 CPS), slightly leading the Po2C family. However, beyond 1,000 CPS, DPPLCF inverts sharply: its Top-K form drops to 0.965 at 1,000 CPS and 0.765 at 10,000 CPS, while its Top-1 form collapses to 0.701 and 0.230. This collapse stems from candidate staleness: when high arrival rates outpace controller refresh cycles, thousands of arrivals funnel onto a single stale candidate, provoking severe herd-effect imbalances.
- **LCF Trade-Off**: LCF achieves the highest fairness at low arrival rates (0.9523 vs. 0.8802 for Po2C at 100 CPS; 0.9989 vs. 0.9880 at 500 CPS) because its controller computes the true global minimum. However, as demonstrated in Fig. 3, LCF achieves this by paying an escalating setup latency and dropping up to 92.5% of connections at higher rates. In short, the Po2C family trades a small, quantified margin of fairness at low loads for connection-setup latency and throughput capacity that LCF cannot match.

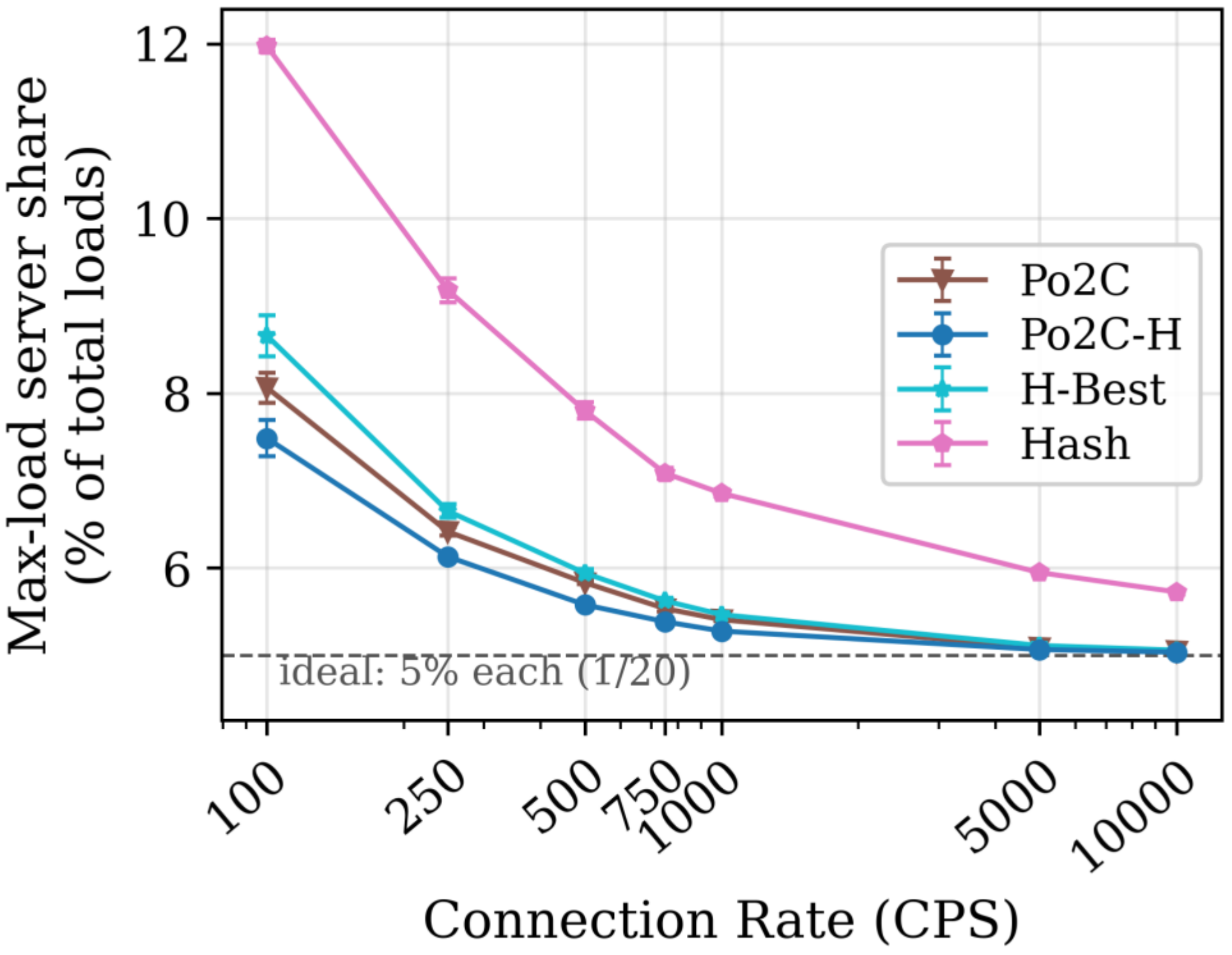

**Fig. 5.** *Maximum server share against offered load over the deployable data-plane approaches, mean over five slots, against the 5.0 percent ideal for a 20-backend pool. The peak-to-mean ratio is this quantity divided by 5.0.*

Because JFI naturally compresses toward 1.0 under high concurrency, the Peak-to-Mean Load Ratio ($\text{mlr} = \max_i x_i / \bar{x}$) provides the most sensitive metric for operational capacity planning. For 20 backends, the ideal load share is exactly 5.00%. As plotted in Fig. 5, the Po2C family converges directly onto the 5.0% boundary. At 10,000 CPS:

- **Po2C** achieves an mlr of **1.010** (maximum server share of 5.05%).
- **Po2C-H** achieves the lowest peak load with an mlr of **1.007** (maximum server share of 5.03%).
- **H-Best** achieves an mlr of **1.012** (maximum server share of 5.06%).
- In contrast, **Hash** flattens at an mlr of **1.145** (maximum server share of 5.73%), placing 14.5% excess load on its most congested backend.

*Note on Flow Completion Time (FCT)*: Comprehensive CDF measurements of Flow Completion Time at 10,000 CPS reveal that once connections are successfully established, FCT distributions across all deployable schemes (Po2C, Po2C-H, H-Best, and Hash) are virtually identical (median FCT 25.6–25.8 ms; 99th percentile 7,783–7,786 ms), confirming that the data-plane two-pass resubmit mechanism imposes zero observable latency penalty on application-layer transfers.

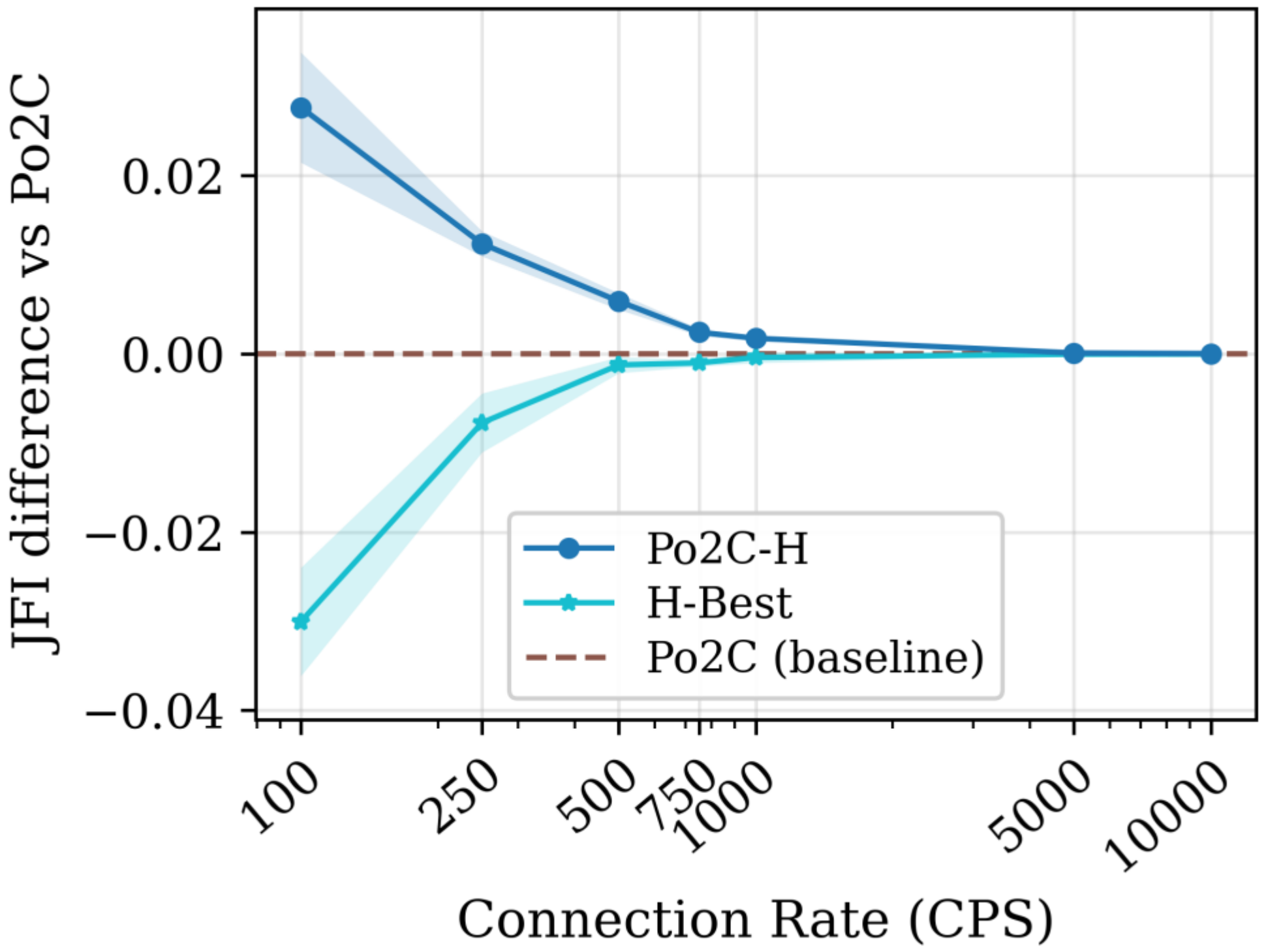

**Fig. 6.** *Change in JFI relative to Po2C, for Po2C-H and H-Best; the shaded band is $\pm 1$ pooled standard deviation at each rate. An all-arms version including Hash and LCF is not shown, since neither is part of the family-internal comparison this figure exists to make.*

To distinguish performance among the three Po2C variants as JFI approaches 1.0, Fig. 6 depicts $\Delta$JFI relative to the canonical Po2C baseline:

- At 100 CPS, **Po2C-H** delivers a $\Delta$JFI gain of **+0.0276** ($5.7\sigma$ above Po2C). Historical memoization provides immediate memory of lightly loaded backends during low-frequency arrivals, preventing unnecessary random allocations to busier servers.
- Conversely, **H-Best** registers a $\Delta$JFI of **−0.0301** ($6.2\sigma$ below Po2C) at 100 CPS. This reveals that sampling breadth is the primary driver of fairness: retaining historical state while halving random exploration incurs a minor fairness penalty under sparse arrivals.
- As offered load increases beyond 5,000 CPS, the law of large numbers dominates, and $\Delta$JFI across all three variants converges within $\pm 0.0005$, with all variants sustaining near-perfect fairness (> 0.9995). Crucially, H-Best is not simply an inferior variant: it trades part of this low-load fairness margin for twice the connection-table capacity.

## D. Dynamic Adaptability and Elastic Scale-Out

Datacenter clusters frequently expand backend capacity to absorb traffic surges. A load balancer must rapidly shift new connections to newly provisioned servers without disrupting established flows. To evaluate this, we expanded the active backend pool from 20 to 25 servers at $t = 20$s under a steady offered load of 2,000 CPS.

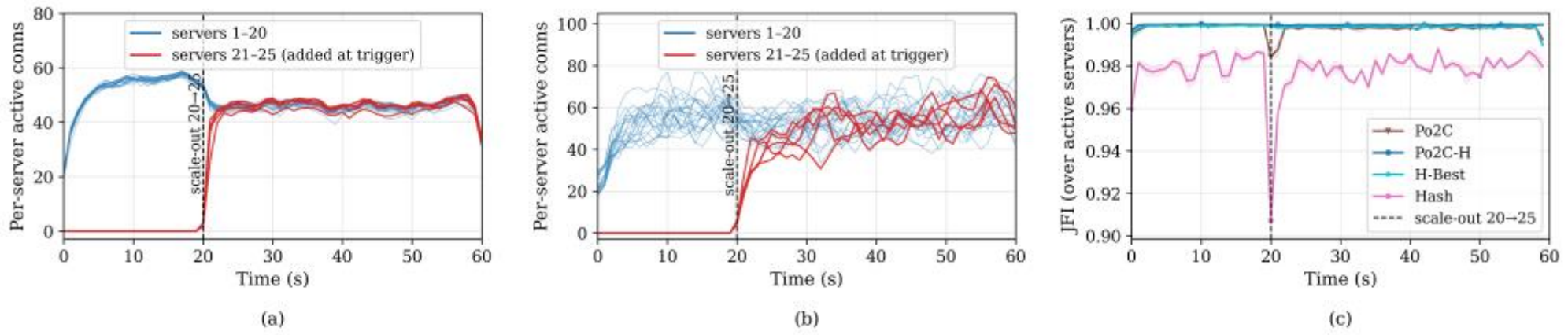

**Fig. 7.** *The scale-out trigger at $t = 20$ s, mean over five slots. (a) Per-backend session load over time for Po2C; each line is one backend, and the five newly added backends (red) start at zero at the trigger. (b) Per-backend session load over time for Hash, same axes as (a). (c) Aggregate JFI against time, computed over the active backends, with $\pm 1\sigma$ shaded. Recovery times quoted in the text are the interval from the trigger until the index first returns to within one percent of its pre-trigger mean.*

1. **Per-Backend Load for Po2C (Fig. 7a)**: When 5 new servers are added at $t = 20$s, their session counters initialize to zero. Random sampling immediately discovers these zero-load backends, routing new connections almost exclusively to the new servers. Within **2.5 seconds**, the new servers achieve parity with the existing cluster, forming a tight, uniform band of 25 servers.

2. **Per-Backend Load for Hash (Fig. 7b)**: In contrast, Hash exhibits wide dispersion before and after expansion. When new servers are added, static 5-tuple hash boundaries assign connections purely based on hash space partitioning. Because elephant flows persist on old servers, the load across servers diverges widely, and significant imbalance persists throughout the trace.
3. **Aggregate JFI Trajectory (Fig. 7c)**: Computed over all 25 active backends after the trigger, Po2C’s JFI dips to 0.987 at its first sample, 1.0 s after the trigger, and is back to 0.998 by 2.1 s; Po2C-H (0.9993) and H-Best (0.9981) barely move. All three then settle at 0.9978–0.9994. In contrast, Hash enters lower (0.9833), plunges to 0.907, takes 4.7 s to return within one percent of its pre-trigger level, and settles at only 0.9809, below the lowest momentary dip of any Po2C variant.

## E. Robustness Across Flow-Size Distributions

To assess sensitivity to traffic skew, we evaluated load balancing performance under three representative traffic distributions at 2,000 CPS:

- **Baseline**: Standard heavy-tailed DCTCP web-search distribution.
- **Mice-Heavy**: High-churn workload dominated by short-lived flows (90% mice flows < 50 KB).
- **Elephant-Heavy**: High-persistence workload with long-lived transfers (25% elephant flows > 5 MB).

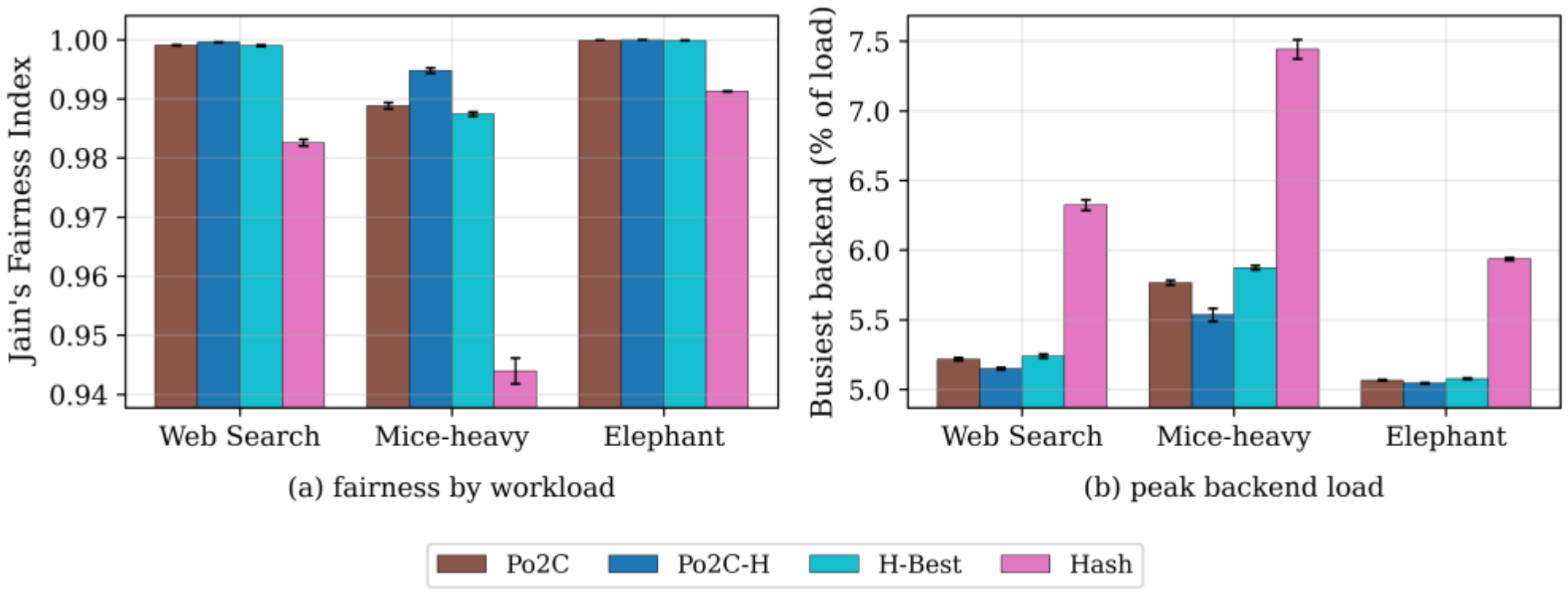

**Fig. 8.** *Fairness and peak load by flow-size mix at 2,000 connections per second, mean over five slots with $1\sigma$ error bars. (a) Jain’s Fairness Index by workload. (b) Busiest-backend share of total load by workload, against the 5.00 percent ideal for a 20-backend pool (Section IV-A).*

Fig. 8 illustrates the 2-pane workload evaluation:

1. **Fairness Across Workloads (Fig. 8a)**: Under the mice-heavy profile, where connection churn is highest, the value of historical memoization is most pronounced. **Po2C-H** achieves a JFI of **0.9948**, significantly outperforming the Po2C baseline (0.9888, a $12\sigma$ gain) and Hash (0.9440). Under the elephant-heavy profile, where persistent flows make load balancing hardest, all Po2C variants sustain JFI above **0.9960**, while Hash drops to 0.9580.
2. **Peak Backend Load Share (Fig. 8b)**: The Po2C family restricts peak backend load share between **5.04% and 5.88%** across all profiles (peak-to-mean ratio 1.107 to 1.175). In contrast, Hash allows the most congested backend to absorb **7.44%** of total load under mice-heavy traffic (peak-to-mean ratio of 1.488), demonstrating substantial vulnerability to traffic skew.

## F. Scalability Across Backend-Pool Sizes

We examine scalability across backend pool sizes under full line-rate traffic:

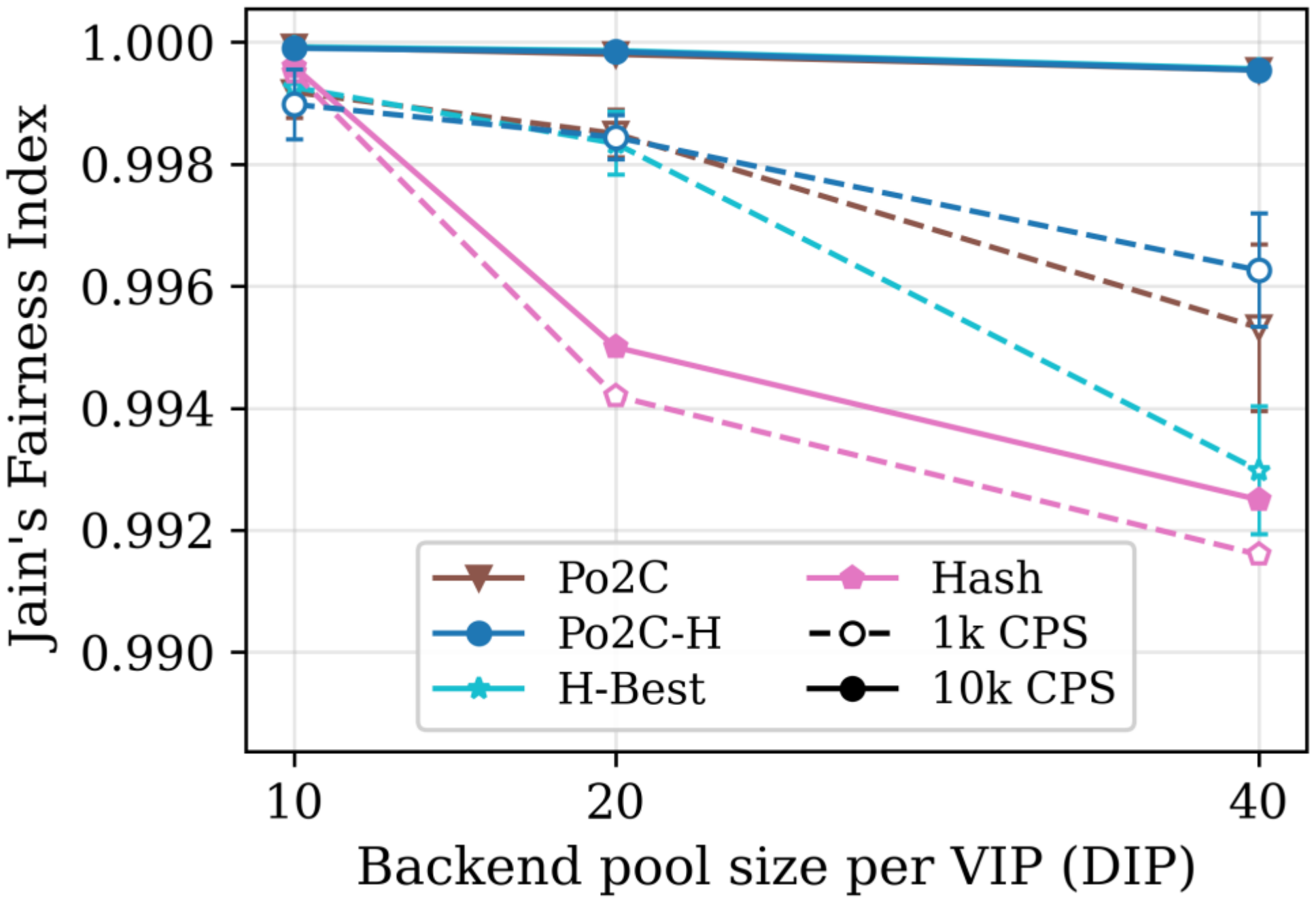

**Fig. 9.** *JFI against backend-pool size at 1,000 and 10,000 connections per second; dashed lines are 1,000 CPS, solid lines are 10,000 CPS. DPPLCF and LCF are omitted so that the remaining approaches can be read against one another; the axis spans roughly 0.008 in total.*

As the server pool scales from 10 to 40 backends, all Po2C variants maintain exceptional fairness. At 1,000 CPS, all variants remain above **0.991** out to 40 backends. At 10,000 CPS, Po2C, Po2C-H, and H-Best cluster tightly near **0.9999** at 10 backends, **0.9998** at 20 backends, and **0.9995** at 40 backends. In contrast, Hash degrades to 0.9925 at 40 backends under 10k CPS, with the gap between Hash and the Po2C family widening significantly. DPPLCF degrades sharply to **0.8550 at 40 backends** (with a large standard deviation of $\pm 0.0328$) because its candidate-refresh loop fails to keep pace with a larger pool.

---

# V. Discussion and Operating Trade-Offs

This section synthesizes the empirical trade-offs among the three Po2C family variants into a concrete operating decision framework, discusses limitations of the active session metric, and outlines practical deployment considerations.

## A. Synthesis of Architectural Trade-Offs

The three architectural configurations within the Po2C family present clear trade-offs across fairness precision, pipeline complexity, and connection table capacity. Table I summarizes their operating parameters and empirical results.

**TABLE I. Operating Characteristics of the Po2C Family Variants.**

| Metric / Parameter | Po2C (Baseline) | Po2C-H | H-Best |
| --- | --- | --- | --- |
| **Selection Rule** | $\min(\text{Rnd}_0, \text{Rnd}_1)$ | $\min(\text{Best}, \text{Rnd}_0, \text{Rnd}_1)$ | $\min(\text{Best,Rnd})$ |
| **Concurrent Connection Capacity** | 262,144 | 262,144 | **524,288** |
| **Physical Match-Action Stages** | 12 of 12 (100.0%) | 12 of 12 (100.0%) | **10 of 12 (83.3%)** |
| **Total Declared Registers** | 12.58 Mb | 12.59 Mb | 15.73 Mb |
| **JFI at 1,000 CPS** | 0.9967 | **0.9984** | 0.9962 |
| **Peak-to-Mean Ratio (10,000 CPS)** | 1.010 | **1.007** | 1.012 |
| **JFI under Mice-Heavy Traffic** | 0.9888 | **0.9948** | 0.9874 |
| **Handshake Success Rate (Worst Case)** | 99.980% | 99.980% | **100.000%** |

## B. Deployment Decision Framework

Based on these empirical findings, we establish the following operational deployment guidelines:

1. **Po2C (Recommended Standard Default)**: Po2C implements the canonical Power-of-Two-Choices algorithm without inter-flow state dependency. It delivers the vast majority of the load balancing advantage over static hashing (reducing peak-to-mean ratio from 1.145 to 1.010) and is directly supported by established queueing theory.

2. **Po2C-H (High-Churn & Skewed Workloads)**: Where highest load uniformity is critical and traffic is dominated by short-lived connections (e.g., RPC-heavy microservices), Po2C-H provides superior performance. Incorporating historical best registers costs merely 6.1 Kb of memory and improves JFI by 0.0060 ($12\sigma$) under mice-heavy traffic.
3. **H-Best (Resource-Constrained & High-Capacity Deployments)**: H-Best offers a compelling architectural compromise. By collapsing load arrays, it recovers 2 physical pipeline stages and requires only one random number generator. This allows the switch to double connection tracking capacity to 524,288 concurrent sessions. For deployments where switch pipeline stages or connection table capacity are the binding constraints, H-Best provides an exceptional design choice with negligible fairness degradation.

## C. Practical Operational Considerations

Active TCP session count serves as an effective load signal for homogeneous request-response workloads. However, when individual transfers exhibit extreme byte-size skew (e.g., massive multi-gigabyte data backups sharing backends with short queries), session count may diverge from true server utilization. Extending the data plane to track cumulative active byte counters alongside connection counts represents a promising avenue that would require no structural alterations to the comparator stages.

Server failure handling is executed asynchronously off the packet forwarding path: an external health checker probes backend nodes and writes maximal load values into the failed server’s load register, causing the in-switch comparator to exclude it from future selections. Operational accounts of large production fabrics report that the failure modes which matter most arise during change rather than at steady state [31], arguing for measuring the drain window concurrently with a pool update rather than in isolation.

---

# VI. Conclusion and Future Work

This paper presents **Po2C**, an autonomous, line-rate Layer-4 load balancer implemented entirely within programmable switching ASICs. By offloading candidate sampling, least-loaded evaluation, and connection state management to hardware-native Power-of-Two-Choices selection and two-pass resubmit primitives, Po2C eliminates the control-plane flow setup bottleneck that compromises earlier LCF and DPPLCF designs.

Extensive hardware testbed evaluations using an Intel Tofino switch and real TCP traffic across 100 to 10,000 CPS demonstrate that Po2C sustains >99.98% handshake completion and 100.000% per-connection consistency while achieving a near-ideal peak-to-mean server load ratio of 1.010. Among the variants, Po2C-H maximizes fairness under short-flow churn, while H-Best reclaims two physical pipeline stages to deliver doubled connection table capacity of 524,288 concurrent sessions.

Future work will focus on scaling the Po2C architecture across multi-tier Leaf-Spine topologies, investigating dynamic weight adjustments for heterogeneous server pools, and combining hardware telemetry sinks with lightweight machine-learning agents to predict traffic bursts without impacting the autonomous data forwarding path.

---